\documentclass[baaa]{baaa}

\usepackage[pdftex]{hyperref}
\usepackage{subfigure}
\usepackage{natbib}
\usepackage{helvet,soul}
\usepackage[font=small]{caption}
\usepackage{multirow}
\usepackage{soul}
\usepackage{xcolor}
\sethlcolor{lime}

\usepackage{upgreek}

\contriblanguage{1}

\contribtype{1}

\thematicarea{5}

\received{\ldots}
\accepted{\ldots}

\title{Tracing fragmentation and precursors of chemical complexity in two molecular cores}

\titlerunning{Fragmentation and  chemistry of molecular cores }

\author{G. Kebroth\inst{1,2}, L. Cladera\inst{2,3}, S. Paron\inst{2} \& M. E. Ortega\inst{2}
}

\authorrunning{Kebroth G. et al.}

\contact{sparon@iafe.uba.ar}

\institute{
Facultad de Ciencias Astron\'omicas y Geof{\'\i}sicas, UNLP, Argentina
\and
Instituto de Astronom{\'\i}a y F{\'\i}sica del Espacio, CONICET--UBA, Argentina
\and
Universidad de Buenos Aires. Facultad de Ciencias Exactas y Naturales. Departamento de F{\'\i}sica. Buenos Aires, Argentina
}

\resumen{El estudio de la fragmentación de grumos en núcleos moleculares es importante para avanzar en la comprensión de cómo se forman las estrellas. Asimismo investigar la química que se da en el interior de dichos núcleos ayuda a comprender los procesos físicos que ocurren en las etapas tempranas de la formación estelar. En este trabajo se presenta un estudio químico y de fragmentación de dos grumos moleculares masivos fríos. Utilizando observaciones del Atacama Large Millimeter Array en la Banda 7, combinando los datos de las configuraciones de antenas de $7\text{ m}$ y $12\text{ m}$, se evaluó el grado de fragmentación de los grumos moleculares analizados.
Luego, utilizando los cubos en la configuración de $7\text{ m}$ se buscaron e identificaron especies moleculares simples que actúan como precursores en las rutas químicas hacia la complejidad molecular que suele darse en los núcleos moleculares calientes. Se identificaron líneas de diversas moléculas, incluyendo isotopólogos de formilio y cianuro de hidrógeno (H$^{13}$CO$^{+}$, HC$^{17}$O$^{+}$, H$^{13}$CN, HN$^{13}$C), y moléculas sulfuradas (SO, SO$_{2}$, H$_{2}$CS). Estas moléculas permitirán en un próximo trabajo explorar condiciones físicas y caracterizar la evolución química en las etapas tempranas de la formación estelar de alta masa. }

\abstract{The study of the fragmentation of clumps in molecular cores is important to advance our understanding of how stars form. Likewise, investigating the chemistry that occurs within the interior of these clumps helps to understand the physical processes taking place in the early stages of star formation. In this work, we present a chemical and fragmentation study of two cold molecular clumps. Using Atacama Large Millimeter Array observations in Band 7, combining data from the $7\text{ m}$ and $12\text{ m}$ antenna configurations, the degree of fragmentation of the analyzed molecular clumps was evaluated.Then, using the $7\text{ m}$ configuration cubes, simple molecular species acting as precursors in the chemical pathways toward the molecular complexity usually found in hot molecular cores were searched for and identified. Lines of various molecules were identified, including formyl and hydrogen cyanide isotopologues (H$^{13}$CO$^{+}$, HC$^{17}$O$^{+}$, H$^{13}$CN, HN$^{13}$C), and sulfur-bearing molecules (SO, SO$_{2}$, H$_{2}$CS). These molecules will allow, in a future work, the exploration of physical conditions and the characterization of the chemical evolution in the early stages of high-mass star formation.}


\begin{document}

\maketitle
\section{Introduction}
\label{intro}

Across the interstellar medium (ISM), dense molecular clouds exhibit a complex hierarchy of filamentary networks that guide gas and dust toward localized, high-mass clumps, typically situated at the intersections of converging filaments \citep{kumar20,beuther25}. Subject to turbulent fragmentation and gravitational instabilities, these massive clumps subsequently fragment into individual compact cores, which serve as the primary sites of high-mass star formation.

Molecular matter is ubiquitous across all spatial and temporal scales associated with star formation. Notably, hot molecular cores host the most complex molecules (Complex Organic Molecules, COMs), evidencing the rich chemistry that accompanies star formation processes (e.g., \citealt{herbst09,jor20,baek22,mininni23}). Consequently, molecular cores represent crucial targets for chemical investigation.

The aim of this work is, on the one hand, to physically characterize clumps by investigating their fragmentation into molecular cores and identifying potential star formation activity, particularly in the form of molecular outflows; and, on the other hand, to chemically characterize these clumps to determine whether they contain sulfur-bearing molecules, simple cyanides, and formylium ion isotopologues. These are important molecular species to analyze the chemical evolution of the regions, which in turn allows to characterize the physical evolution of the star forming processes (see \citealt{martinez24,taboada26a,taboada26b}).

As part of an ongoing study of a sample of 10 cold and massive molecular clumps, here we present preliminary results for two regions: G328.8087+0.6328 (G328) and G333.4659-0.1641 (G333). Both regions contain ATLASGAL sources \citep{urqu14}, massive molecular clumps that at such spatial scales have been cataloged as early stage. G328 and G333, located at distances of 2.9 and 2.7 kpc, respectively, are associated with Extended Green Objects \citep[EGOs;][]{cyga08}, suggesting, at least at clump spatial scales, star formation activity.

\begin{figure}[h]
  \centering
   \includegraphics[width=6.8cm]{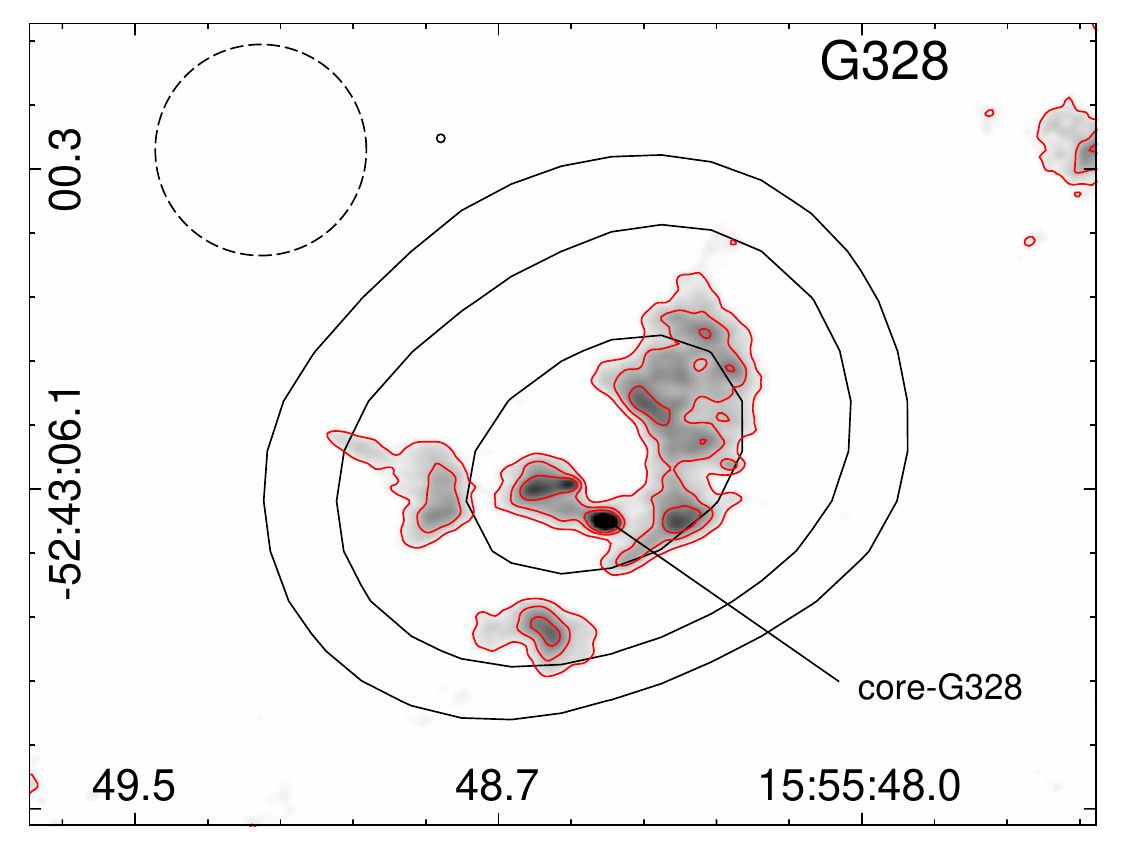}
  \caption{Continuum emission at 0.87 mm toward G328 in both ALMA configurations. The black contours, with levels of 1.0, 1.5, and 2.5 Jy beam$^{-1}$, correspond to the 7\,m configuration. The grayscale map with red contours (levels of 0.01, 0.02, and 0.03 Jy beam$^{-1}$) corresponds to the 12\,m configuration. The first contour in each case represents the 5$\sigma$ rms noise level. At the top left corner, the dashed circle and the small circle right indicate the beams for both observations, respectively. }
  \label{g328}
\end{figure}

\section{Data}

Data were retrieved from the Atacama Large Millimeter Array (ALMA) Science Archive\footnote{http://almascience.eso.org/aq/} (project 2013.1.00960; PI: T. Csengeri). The observations were done in Band 7 with both antenna configuration, 7 and 12\,m, with angular resolution of 3$.\!\!^{\prime\prime}$4 and 0$.\!\!^{\prime\prime}$14, respectively. 
It is worth noting that the continuum observation with the 7\,m (ACA) configuration traces the emission at the spatial scale of the clump or its most intense structure, without resolving the internal substructure due to the size of the synthesized beam. On the other hand, the higher angular resolution observations obtained with the 12\,m configuration allow us to resolve the clump into multiple internal cores or fragments, filtering out extended envelope emission and revealing the true fragmentation scale of the system.

The data cubes analyzed to identify molecular lines correspond to the observations in the 7\,m configuration and cover the frequency ranges of  333.425--335.416, 335.3--337.291, 345.342--347.334, and 347.175--349.167 GHz (spectral windows, spw, 3, 2, 1, and 0, respectively) with a spectral resolution of 1.1 MHz. In the case of G333, we also utilized the spw1 data cube from the 12\,m antenna configuration, which covers the $^{12}$CO J=3--2 line (same spectral resolution as the rest of the data), to investigate potential molecular outflows at high angular resolution; these data are not available for the other source.

\begin{figure}[h]
  \centering
   \includegraphics[width=6.8cm]{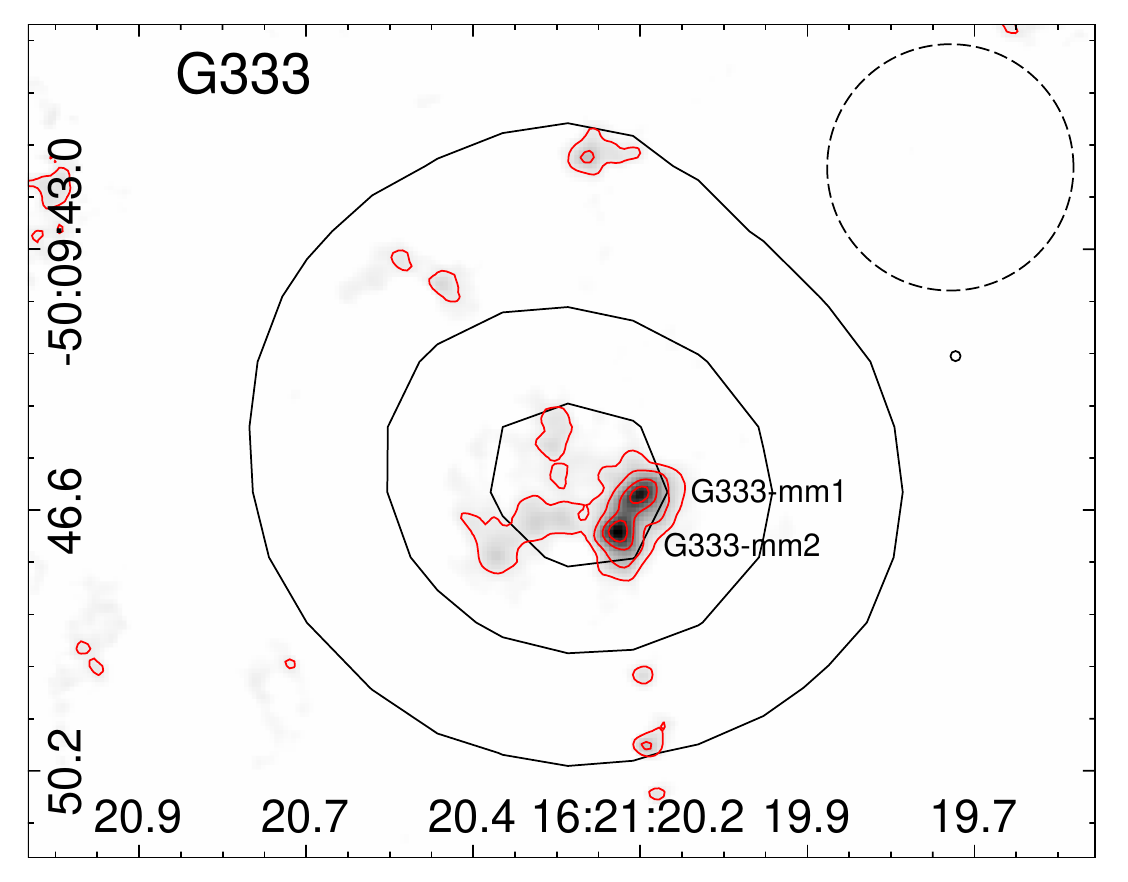}
  \caption{Continuum emission at 0.87 mm toward G333 in both ALMA configurations. The black contours, with levels of 0.4, 1.0, and 1.4 Jy beam$^{-1}$, correspond to the 7\,m configuration. The grayscale map with red contours (levels of 0.01, 0.02, 0.04, and 0.06 Jy beam$^{-1}$) corresponds to the 12\,m configuration. The first contour in each case represents the 5$\sigma$ rms noise level. At the top right corner, the dashed circle and the small circle below indicate the beams for both observations, respectively. }
  \label{g333}
\end{figure}

\section{Results}

To compare the structure of the 0.87 mm continuum emission across different spatial scales, Figs.\,\ref{g328} and \ref{g333} combines the observations from both ALMA configurations toward sources G328 and G333, respectively. The extended emission detected with the 7\,m array is displayed as black contours, overlaid on the grayscale map and red contours that represent the compact, well-resolved structure captured by the 12\,m array. Both clumps exhibit internal structure with multiple fragments. Specifically, G328 presents a main core near its center as part of a chain of cores along a filamentary structure. G333, for its part, reveals two prominent cores. It is worth mentioning that magnetic fields associated with these cores have been studied by \citet{saha24}, who named them mm1 and mm2. Following the authors, we adopt G333-mm1 and G333-mm2.

To calculate the mass of the gas ($M_{\text{gas}}$) of the three molecular cores mentioned above, we utilized the equation presented in \citet{kauff08}:   

\begin{eqnarray*}
{ M_{\rm gas} = 0.12~{\rm M_{\odot}}\left[exp\left(\frac{1.439}{(\lambda/{\rm mm})(T_{\rm dust}/10~{\rm K})}\right) -1 \right]} \nonumber \\
{\times  \left(\frac{\kappa_{\nu}}{0.01 \rm ~cm^{2}g^{-1}} \right)^{-1}\left(\frac{S_{\rm int} }{\rm Jy} \right) \left( \frac{d}{100~{\rm pc}} \right)^{2} \left( \frac{\lambda}{\rm mm}\right)^{3}   }
\end{eqnarray*}

\noindent We adopted a dust opacity of $\kappa_{\nu} = 0.0185\,\text{cm}^2\,\text{g}^{-1}$ at an observing wavelength of $\lambda = 0.87\,\text{mm}$ \citep{csengeri2017}, and a uniform dust temperature of $T_{\text{dust}} = 50\,\text{K}$. This moderate temperature was chosen to account for the fact that EGOs are typically associated with warm gas. Using the kinematic distances mentioned in Section \ref{intro} and the integrated fluxes for each core, which were derived from the continuum images using CASA software, we estimate the masses presented in Table\,\ref{mass}. Having calculated the mass of the selected cores at high angular resolution, for comparison it is worth noting that the mass derived from the continuum emission using the 7\,m array configuration is 120 M$_{\odot}$ for G333 \citep{saha24} and 158 M$_{\odot}$ for G328 (from our continuum measurement of $S_{\rm int} = 11.2$ Jy).

\begin{table}[ht]
\tiny
    \centering
    \caption{Integrated millimeter flux and mass of each core.}
    \label{mass}
    \begin{tabular*}{\columnwidth}{@{\extracolsep{\fill}}lcccc}
        \hline\hline
        Parameter & core-G328 & G333-mm1 & G333-mm2\\
        \hline
        $S_{\rm int} (\text{Jy}) $ & 0.24 $\pm$ 0.02 & 0.39 $\pm$ 0.04 & 0.34 $\pm$ 0.03\\
        Mass (M$_{\odot} $) & 3.4 $\pm$ 0.4 & 4.8 $\pm$ 1.2 & 4.2 $\pm$ 0.9\\
        \hline
     %\multicolumn{4}{l}{\tiny Error in masses arises mainly from error in distances ($\sim$ 20\%).}\\
    \end{tabular*}
\end{table}

\begin{figure}[h!]
  \centering
   \includegraphics[width=3.6cm]{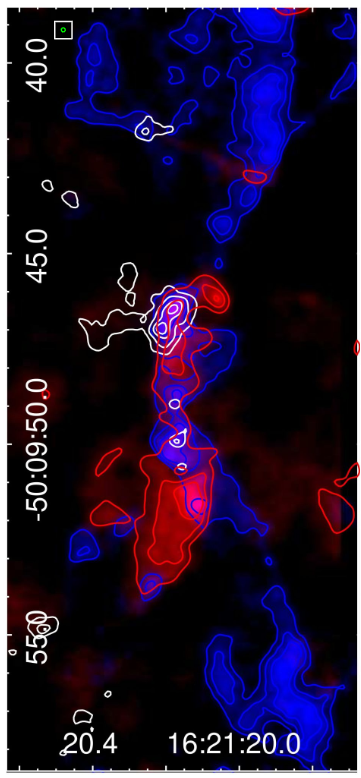}
  \caption{$^{12}$CO 3-2 line integrated between $-48$ and $-88$ km s$^{-1}$  (blue) and  $-15$ and $-40$ km s$^{-1}$ (red) toward G333. The systemic velocity of the cores is $-45$ km s$^{-1}$.  The levels of the contours are 1.4, 2.8, and 4.1 Jy beam$^{-1}$ km s$^{-1}$ (red), and 0.8, 1.4, and 2.5 Jy beam$^{-1}$ km s$^{-1}$ (blue). The rms noise level of the blue- and red-shifted emissions are 0.2 and 0.4 Jy beam$^{-1}$ km s$^{-1}$, respectively.  White contours are the same as presented in Fig.\,\ref{g333}, showing the cores uncovered in the region. The box at the upper left corner shows the beam of the observations.}
  \label{outflow}
\end{figure}

In the case of the clump G333, using the spw1 data from the 12\,m array (0.14 arcsec), we detected molecular outflow activity traced by the $^{12}$CO J=3--2 transition (see Fig.\,\ref{outflow}) associated with both the northern and southern main cores. As a complementary result, \citet{saha24} have shown the presence of these molecular outflows. However, their velocity integration ranges are different than those selected here. We have carefully examined the CO emission and find extended emission across the velocity ranges from $-48$ to $-88$ km s$^{-1}$, and $-15$ to $-40$ km s$^{-1}$, yielding a somewhat different picture from that presented by the mentioned authors, with outflows showing slightly different morphologies. Blue- and red-shifted lobes aligned along the North–South direction can be identified in association with the main cores, although the precise origin of this activity remains to be determined.

\begin{figure}[h!]
  \centering
   \includegraphics[width=7cm]{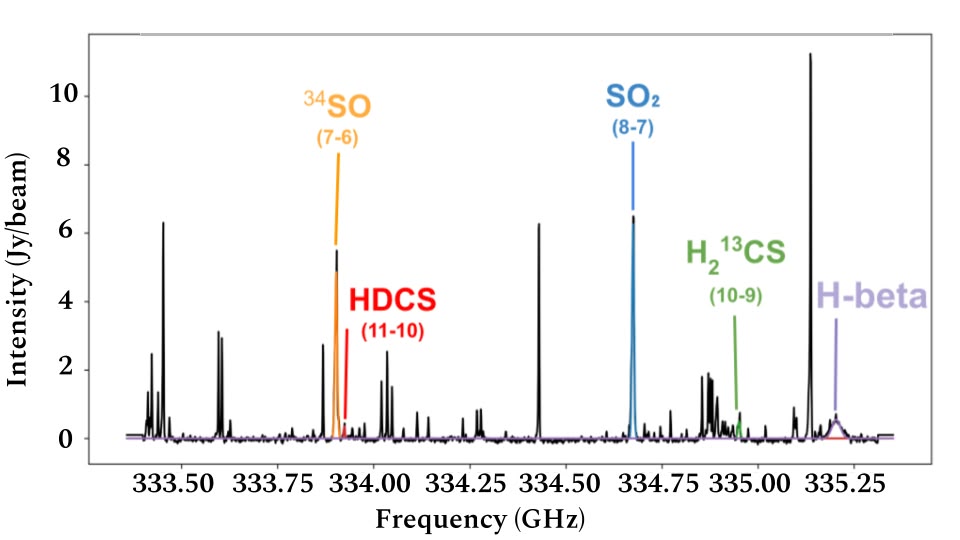}
   \includegraphics[width=7cm]{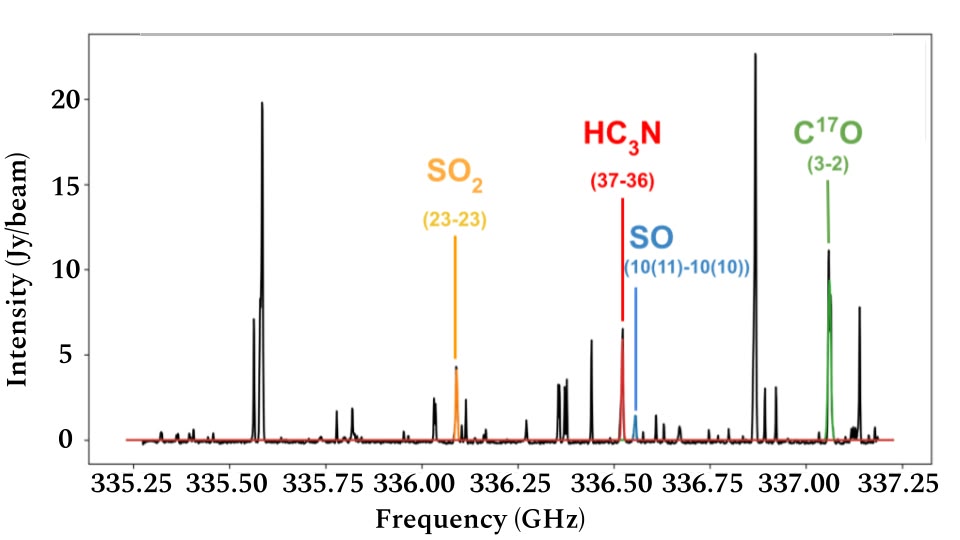}
      \includegraphics[width=7cm]{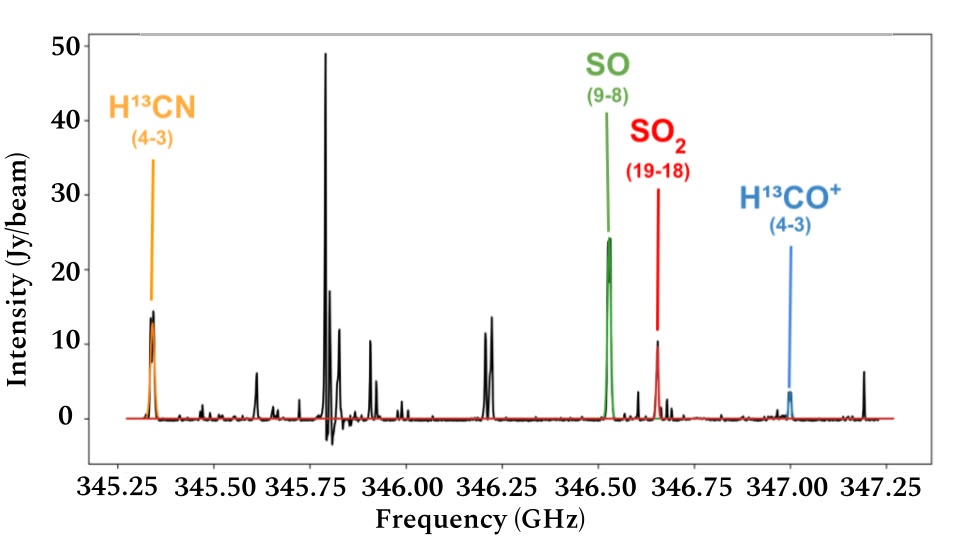}
      \includegraphics[width=7cm]{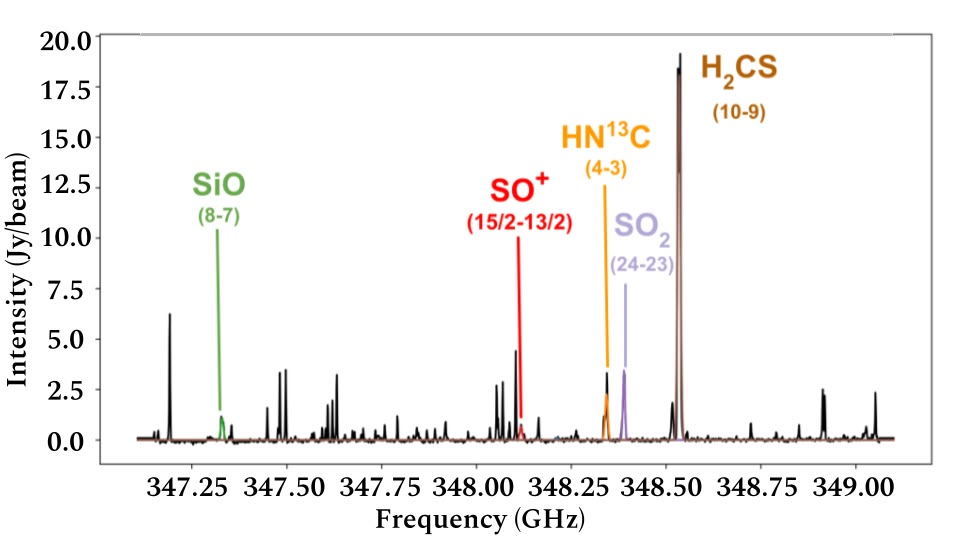}
  \caption{Spectra obtained from a beam-sized region toward the peak of the continuum emission in the 7\,m configuration of G328. Molecular
  lines are identified and Gaussian fits are included (colored curves).}
  \label{espectrG328}
\end{figure}

\begin{figure}[h!]
  \centering
  \includegraphics[width=7cm]{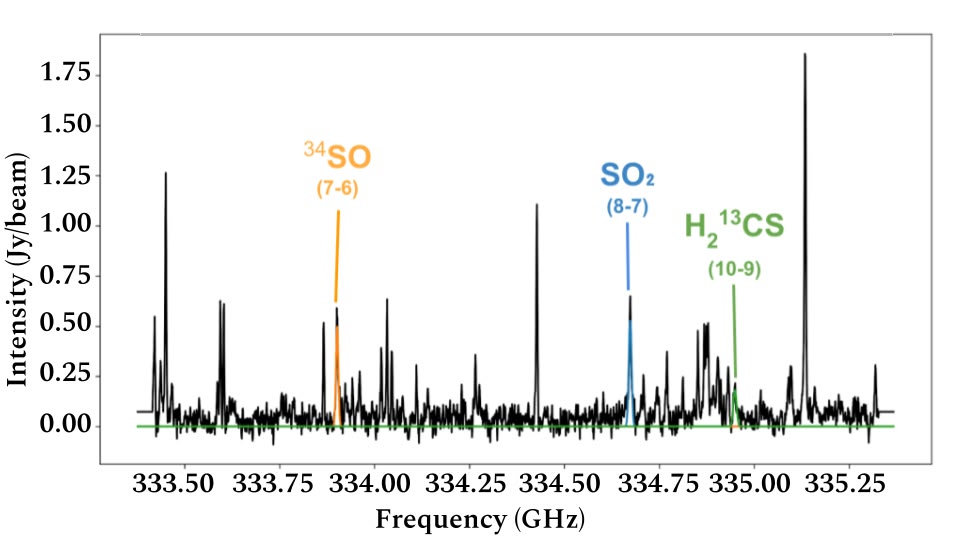}
   \includegraphics[width=7cm]{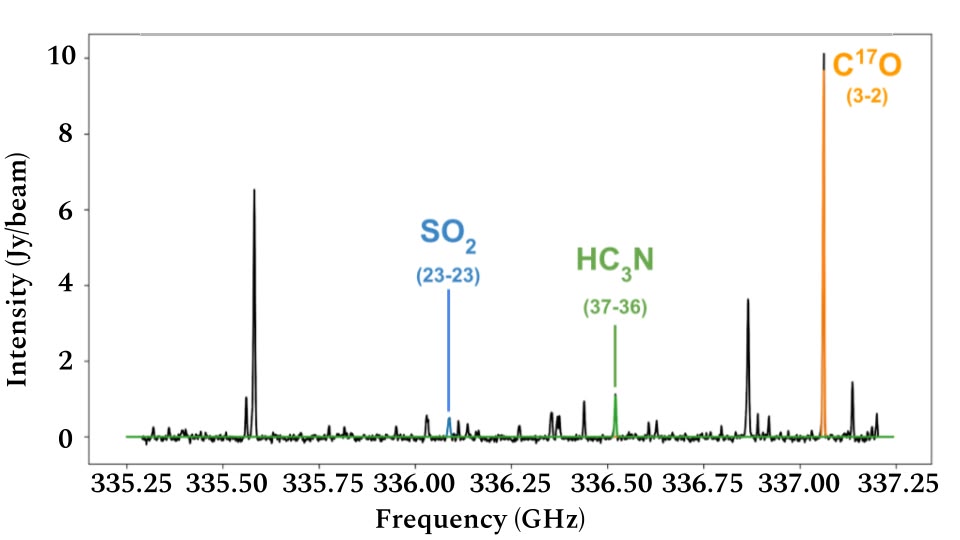}
   \includegraphics[width=7cm]{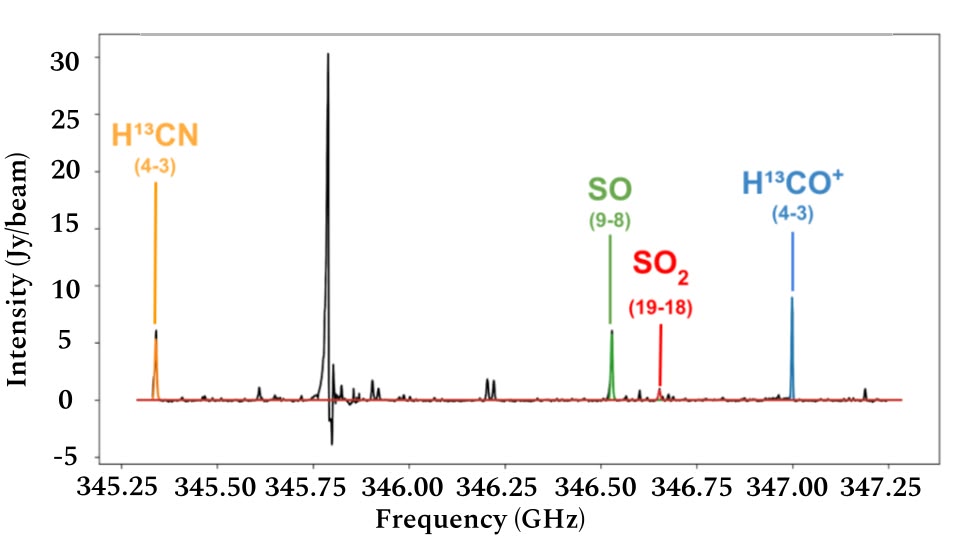}
   \includegraphics[width=7cm]{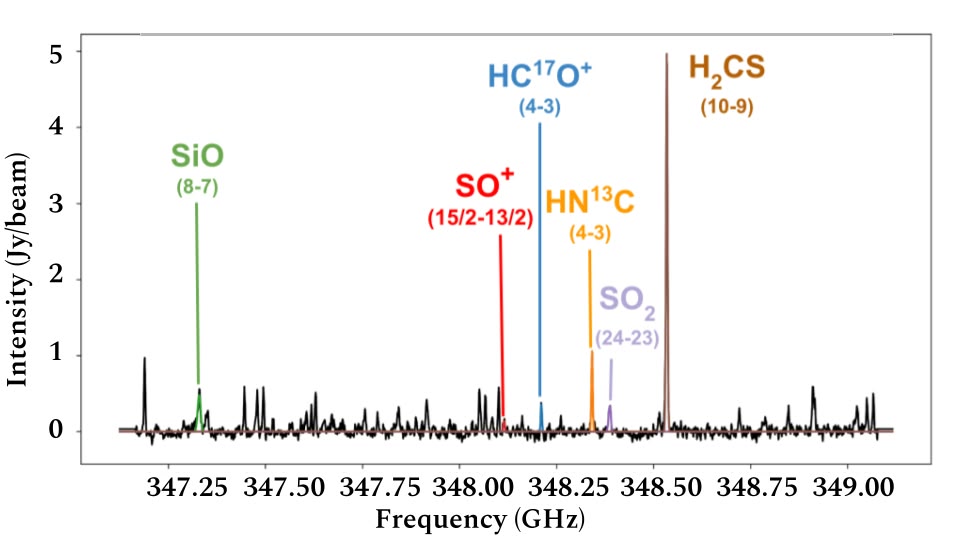}
  \caption{Spectra obtained from a beam-sized region toward the peak of the continuum emission in the 7\,m configuration of G333. Molecular
  lines are identified and Gaussian fits are included (colored curves). }
  \label{espectrG333}
\end{figure}

To characterize the chemistry of the observed large-scale structures, we extracted the spectra shown in Figs.\,\ref{espectrG328} and \ref{espectrG333} (for regions G328 and G333, respectively) from a beam-sized region toward the peak of the continuum emission in the 7\,m configuration. We identified several molecular lines and fitted Gaussian profiles to them. Due to space constraints, the parameters of the Gaussian fits are omitted here and will be reported and utilized in a future work. Here, we limit our scope to presenting the identified molecules within the four spectral windows. In the spectra, in addition to the searched sulfur-bearing molecules, simple cyanides and formylium ions, we also mark lines of SiO and C$^{17}$O because the former can serve as a tracer of shock chemistry associated with protostellar outflows, while the latter can provide an unbiased diagnostic of dense gas kinematics without optical depth saturation.
  
\section{Discussion}

The high angular resolution and sensitivity of ALMA observations toward G328 and G333 provide a detailed view of the fragmentation processes and dynamical evolution during the early stages of massive star formation, which typically remains undetected with observations at clump spatial scales. Indeed, the clumps presented in this work are cataloged as cold, massive clumps, suggesting the absence of star formation activity inside.

Clump G328 exhibits clear fragmentation into several molecular cores  distributed along a filament like structure, with the most intense one located near the center (named core-G328). Thus, we can see that a $158\,\mathrm{M}_{\odot}$ clump is resolved into several fragments, with a central and most intense one of $\sim 3.5\,\mathrm{M}_{\odot}$.
The presence of the $\mathrm{H}\beta$ radio recombination line toward G328 reveals that the gas in this clump is partially ionized, pointing to an advanced evolutionary stage in star formation consistent with the presence of young H{\scriptsize II} regions.

Several fragments are also visible toward G333 clump; most notably, the presence of two dominant cores at the center of the condensation, separated by $\sim$1700 au \citep{saha24}. It is worth noting that these cores, with masses of about 4 M$_{\odot}$, lie within a clump with a mass of 120\,M$_{\odot}$.
This result, together with the case of G328, shows that the clumps are fragmenting into low- to intermediate-mass condensations rather than concentrating mass into a single massive core.

Both analyzed regions exhibit rich emission from sulfur-bearing species, supporting that these clumps and cores are ideal sites to study the intriguing interstellar sulfur chemistry (e.g., \citealt{martinez24,taboada26b}). In a future study, we will compare the chemical information that can be extracted at the clump scale (presented here) with that at the core scale by analyzing cubes available from the 12\,m antenna configuration. 

Molecular outflow activity is detected toward clump G333. While such outflows were reported by \citet{saha24}, we find emission over different velocity ranges, yielding somewhat different structures. Figure\,\ref{outflow} displays two blue lobes aligned along the north-south direction and a prominent red lobe to the south, serving as the counterpart to one of the northern blue lobes. The red counterpart to the southern blue lobe, however, is less conspicuous. Due to the presence of at least two protostellar objects, a future study based on what is presented in Fig.\,\ref{outflow} will investigate the possibility of colliding molecular outflows, similar to the analysis in \citet{arazi26}.

\begin{acknowledgement}
 We thank the anonymous referee for the useful comments and corrections. This paper makes use of the following ALMA data: ADS/JAO.ALMA\#2015.1.01086.S. ALMA is a partnership of ESO (representing its member states), NSF (USA) and NINS (Japan), together with NRC (Canada), NSTC and ASIAA (Taiwan), and KASI (Republic of Korea), in cooperation with the Republic of Chile. The Joint ALMA Observatory is operated by ESO, AUI/NRAO and NAOJ.
\end{acknowledgement}

%%%%%%%%%%%%%%%%%%%%%%%%%%%%%%%%%%%%%%%%%%%%%%%%%%%%%%%%%%%%%%%%%%%%%%%%%%%%%%
%  ******************* Bibliografía / Bibliography ************************  %
%                                                                            %
%  -Ver en la sección 3 "Bibliografía" para mas información.                 %
%  -Debe usarse BIBTEX.                                                      %
%  -NO MODIFIQUE las líneas de la bibliografía, salvo el nombre del archivo  %
%   BIBTEX con la lista de citas (sin la extensión .BIB).                    %
%                                                                            %
%  -BIBTEX must be used.                                                     %
%  -Please DO NOT modify the following lines, except the name of the BIBTEX  %
%  file (without the .BIB extension).                                       %
%%%%%%%%%%%%%%%%%%%%%%%%%%%%%%%%%%%%%%%%%%%%%%%%%%%%%%%%%%%%%%%%%%%%%%%%%%%%%% 

\bibliographystyle{baaa}
\small
\bibliography{ref}

\end{document}